\documentclass[11pt]{amsart}
\usepackage{amssymb,amsmath}
\usepackage{amsthm}
\usepackage{xcolor}
\usepackage{cancel}
\usepackage{url}
\usepackage{mathtools}
\usepackage{needspace}
\usepackage[colorlinks,linkcolor=blue, citecolor=blue]{hyperref}
\usepackage{listings}
\newtheorem{theorem}{Theorem}
\newtheorem{proposition}[theorem]{Proposition}

\newtheorem{corollary}[theorem]{Corollary}

\theoremstyle{definition}

\allowdisplaybreaks[3]

\newcommand*{\fd}
[2]{\mathchoice{\frac{\delta#1}{\delta#2}}
  {\delta #1/\delta#2}{\delta#1/\delta#2}{\delta#1/\delta#2}}

\begin{document}

\title[Hamiltonian systems and commutation varieties]{Hamiltonian systems of conservation laws\\ and bilinear commutation varieties}

\author[X. Luo]{Xiaoman Luo$^{*}$}

\author[R. La Scala]{Roberto La Scala$^{**}$}

\author[S. Opanasenko]{Stanislav Opanasenko$^{\dagger}$}

\author[R. Vitolo]{Raffaele Vitolo$^{\ddagger}$}

\address{$^{*}$ Shandong University of Science and Technology,
College of Mathematics and Systems Science, 579 qianwangang Road, West Coast
new area, Qingdao, Shandong, 266590, PR China}
\email{luoxiaoman\_yjs@163.com}

\address{$^{**}$ Dipartimento Interuniversitario di Fisica, Universit\`a
degli Studi di Bari ``Aldo Moro'', Via Orabona 4, 70125 Bari, Italy}
\email{roberto.lascala@uniba.it}

\address{$^{\dagger}$ Institute of Mathematics of NAS of Ukra\"\i{}ne,
3 Tereshchenkivska Str., 01024 Kyiv, Ukra\"\i{}ne}
\email{stanislav.opanasenko@le.infn.it}

\address{$^{\ddagger}$ Dipartimento di Matematica e Fisica
``E. De Giorgi'',\newline Universit\`a del Salento, via per Arnesano,
73100 Lecce, Italy and INFN Sezione di Lecce}
\email{raffaele.vitolo@unisalento.it}

\thanks{XL was funded by a fellowship of the China Scholarship Council. RL was
  supported by the MUR PRIN 2022SC project, Grant
  No. 2022RFAZCJ. XL, SO and RV were supported by the project MMNLP, CSN4 of
  Istituto Nazionale di Fisica Nucleare, and by the Department of Mathematics
  and Physics ``E. De Giorgi'' of the Universit\`a del Salento.  }

\dedicatory{Dedicated to F. Oliveri on the occasion of his 65th birthday.}


\begin{abstract}
  Commuting Hamiltonian systems of conservation laws enter the construction
  of bi-Hamiltonian pairs of differential operators. We describe the linear
  families of Hamiltonian systems associated with canonical third-order
  homogeneous operators in low dimensions. Then, we study three explicitly
  specified bilinear commutation systems arising from flux ans\"atze, whose
  matrix conventions and relation to the Hamiltonian families are stated
  separately. We determine their solution varieties, polynomial
  parametrizations, irreducible components and radical structure. Two of
  the ideals are nonradical; their coordinate rings have a nonzero
  principal nilradical whose square is zero. The algebraic classification
  includes degenerate configurations and exceptional fibres.
\end{abstract}

\maketitle

\tableofcontents

\section{Introduction}
\label{sec:introduction}

Hamiltonian systems of PDEs are a keystone of the theory of Integrable
Systems. Compatible pairs of Hamiltonian operators define integrable
hierarchies, and are a remarkable object of study (see, for example,
\cite{Dorfman:DSInNEvEq,Olver:ApLGDEq,Dickey:SEqHS}). We recall that a pair of
Hamiltonian operators $A_1$, $A_2$ is compatible if and only if the linear
combination $\lambda A_1 + \mu A_2$ is a Hamiltonian operator for every value
of the constants $\lambda$, $\mu$.

In some distinguished cases, one Hamiltonian operator and suitable
commuting Hamiltonian systems suffice to construct bi-Hamiltonian pairs
\cite{lorenzoni25:_compat_hamil,lorenzoni23:_bih_kdv_monge,
  lorenzoni23:_projec_kdv}.

More particularly, in \cite{LSV:bi_hamil_kdv} the class of bi-Hamiltonian
systems of KdV-type was introduced. Here, the compatible pair of Hamiltonian
operators $A_1$, $A_2$ is made in the following way:
\begin{equation}
  \label{eq:8}
  A_1 = P_1,\qquad A_2 = Q_1 + \epsilon^k R_{k+1},
\end{equation}
where $P_1$, $Q_1$ are first-order nonlocal homogeneous Hamiltonian operators
of Ferapontov type (repeated pairs of lower and upper indices are summed as
usual):
\begin{equation}\label{eq:4}
  P^{ij}_1=g^{ij}\mathrm D_x + \Gamma^{ij}_s u^s_x
  + c^{\alpha\beta}w^i_{\alpha k}u^k_x\mathrm D_x^{-1}w^j_{\beta
    l}u^l_x,
\end{equation}
and $R_{k+1}$ is a homogeneous Hamiltonian operator of degree $k+1$. In this
paper, we consider the case $k=2$, hence $R_3$ has
homogeneity degree $3$; such operators can always be written in canonical
Doyle--Pot\"emin form:
\begin{equation}
  \label{eq:3}
  R_3^{ij} = \partial_x(f^{ij}\partial_x + c^{ij}_k u^k_x)\partial_x.
\end{equation}
In $P_1$, $Q_1$, $R_3$ we assume that the leading coefficient matrices are
non-degenerate.

Compatibility between $A_1$, $A_2$ is equivalent to the compatibility of the
three operators $P_1$, $Q_1$ and $R_{k+1}$. Such a class includes the KdV
equation, the AKNS system, a dispersive water waves system and many others (see
\cite{LSV:bi_hamil_kdv}), so the class is worth considering.

The conditions under which the above operators $P_1$ and $R_3$ are Hamiltonian
are well known, and we will not repeat them here; we point to
\cite{lorenzoni25:_compat_hamil} for all details. We just recall that the
inverse $(f_{ij})$ of the leading coefficient matrix $(f^{ij})$ of $R_3$ has
the following factorization:
\begin{equation}
  \label{eq:12}
  f_{ij} = \phi_{\alpha\beta} \psi^\alpha_i\psi^{\beta}_j,\qquad \alpha,\beta =
  1,\ldots, n,
\end{equation}
where $\phi_{\alpha\beta}$ is a symmetric non-degenerate constant matrix of
dimension $n$ and $\psi^\alpha_i = \psi^\alpha_{ik}u^k + \omega^\alpha_i$,
$\psi^\alpha_{ij}= - \psi^\alpha_{ji}$, where $\psi^\alpha_{ij}$,
$\omega^\alpha_i$ are constants.

The compatibility conditions for $P_1$ and $R_3$ are studied in
\cite{lorenzoni25:_compat_hamil}. We recall the following necessary
consequences, which motivate the linear Hamiltonian families and the
bilinear commutation problems considered here. No assertion of
minimality or independence of this list is needed below.
\Needspace{7\baselineskip}
\begin{theorem}[\cite{lorenzoni25:_compat_hamil}]
  If the Hamiltonian operators $P=P_1$ and $R=R_3$ above are compatible,
  then the following conditions hold:
  \begin{enumerate}
    \item the coefficients $w^i_{\alpha k}u^k_x$ of the nonlocal part of $P$
      have the form of a total $x$-derivative:
      $w^i_{\alpha k}u^k_x = (w^i_{\alpha})_x$;
    \item the first-order systems
      of conservation laws
      \begin{equation}
        \label{eq:10}
        u^i_t = (w^i_{\alpha})_x
      \end{equation}
      are Hamiltonian with respect to $R$: there exists a Hamiltonian density
      $H$ such that
  \begin{equation*}
    u^i_t = (w^i_\alpha)_x = w^i_{\alpha ,k}u^k_x
    = R^{ih}\left(\fd{H}{u^h}\right).
  \end{equation*}
\item the leading coefficient matrix $g=(g^{ij})$ has the form
  \begin{equation}\label{eq:13}
    g^{ij} = \psi^i_\gamma Z^{\gamma j} + \psi^j_\gamma Z^{\gamma i}
    -c^{\alpha\beta}w^i_\alpha w^j_\beta,
  \end{equation}
  where $Z^{\gamma j} = \eta^{\gamma j}_k u^k + \xi^{\gamma j}$ and the vector
  functions $(V^{i,j})$,  $V^{i,j}= \psi^i_\gamma Z^{\gamma j}$ are, for every
  $j=1,\ldots, n$, a Hamiltonian system with respect to $R$;
\item the following condition holds:
\begin{equation}
    \label{eq:221}(\Gamma^{ij}_k-\Gamma^{ji}_k)f^{kp}
    + (\Gamma^{pj}_k-\Gamma^{jp}_k)f^{ki}
     + (c^{pi}_kg^{kj} - c^{pj}_k g^{ki}) + (c^{ip}_kg^{kj} - c^{ij}_kg^{kp}) =
     0.
   \end{equation}
\end{enumerate}
\end{theorem}
(Note that commas before indices, like in $,k$, denote partial derivatives with
respect to $u^k$.)

It is well known that the conditions under which the system of first-order
conservation laws~\eqref{eq:10} is Hamiltonian with respect to a given
Hamiltonian operator $R$ have the following form:
\begin{enumerate}
  \item $w^i_\alpha = \psi^i_\gamma Z^{\gamma}_{\alpha}$, where
    $(\psi^i_\gamma)=(\psi^\gamma_i)^{-1}$ and $Z^{\gamma}_{\alpha} =
    \eta^\gamma_{\alpha k}u^k + \xi^\gamma_\alpha$;
  \item  the constants $\eta^\gamma_{\alpha k}$ and $\xi^\gamma_\alpha$
    are solutions of the linear algebraic system
  \begin{subequations}\label{eq:9}
    \begin{align}
    &\phi_{\beta\gamma}[\psi_{ij}^{\beta}\eta_{\alpha k}^{\gamma }
      +\psi_{jk}^{\beta}\eta_{\alpha i}^{\gamma }
      +\psi_{ki}^{\beta}\eta_{\alpha j}^{\gamma }]=0,
    \\
    & \phi_{\beta\gamma}[\psi_{ik}^{\beta}\xi^{\gamma }_\alpha
      +\omega_{k}^{\beta}\eta_{\alpha i}^{\gamma }
      -\omega_{i}^{\beta}\eta_{\alpha k}^{\gamma }]=0.
\end{align}
\end{subequations}
\end{enumerate}
Analogously, for each fixed $\ell=1,\ldots,n$, the system
\begin{equation}
  \label{eq:14}
  u^i_t = (V^{i,\ell})_x = (\psi^i_\gamma Z^{\gamma\ell})_x,
\end{equation}
where $Z^{\gamma\ell}=\eta^{\gamma\ell}_k u^k+\xi^{\gamma\ell}$,
is Hamiltonian with respect to $R$ if its coefficients satisfy
\begin{align*}
 &\phi_{\beta\gamma}\bigl[
 \psi^\beta_{ij}\eta^{\gamma\ell}_k+
 \psi^\beta_{jk}\eta^{\gamma\ell}_i+
 \psi^\beta_{ki}\eta^{\gamma\ell}_j\bigr]=0,\\
 &\phi_{\beta\gamma}\bigl[
 \psi^\beta_{ik}\xi^{\gamma\ell}+
 \omega^\beta_k\eta^{\gamma\ell}_i-
 \omega^\beta_i\eta^{\gamma\ell}_k\bigr]=0.
\end{align*}
Here $\ell$ labels the system, whereas $i,j,k$ are the indices in
its Hamiltonian conditions.

For the above reasons, it is clear that the problem of explicitly finding all
Hamiltonian systems of third-order operators is an important preliminary
problem within the more general problem of finding bi-Hamiltonian pairs of the
type that is considered in this paper.

When Hamiltonian fluxes are used in the nonlocal part of a first-order
Hamiltonian operator of Ferapontov type, they must also satisfy mutual
commutation conditions \cite{lorenzoni25:_compat_hamil}. In particular,
\begin{equation}
  \label{eq:16}
  w^{i}_{\alpha,p} w^{p}_{\beta,j}
  = w^{i}_{\beta,p} w^{p}_{\alpha,j}.
\end{equation}
These are additional bilinear conditions on pairs of fluxes, imposed
after solving the linear Hamiltonian conditions~\eqref{eq:9}.

We use the classification of third-order Hamiltonian operators in
low dimensions ($n=1,2,3$) from \cite{FPV14} and describe the corresponding
linear families of Hamiltonian systems. Section~\ref{sec:bilinear-systems}
then studies three explicitly specified bilinear commutation systems.
Their flux ans\"atze and matrix conventions are given there. The algebraic
results classify those systems; they are not asserted to classify all
commuting Hamiltonian pairs for the operators listed in the preceding section.

\section{Hamiltonian systems of \texorpdfstring{$R$}{R}}

Classifications of Hamiltonian systems follow the classification of third-order
operators $R$.  We will use two groups of transformations: the group of
affine transformations
\begin{equation}
  \label{eq:18}
  \tilde{u}^i = A^i_ku^k + A^i_0,
\end{equation}
and the group of reciprocal projective transformations:
\begin{gather}
  \label{eq:1}
  \tilde{u}^i = \frac{A^i_ku^k + A^i_0}{\Delta},\qquad \Delta = A^0_ku^k +
  A^0_0,
  \\[2mm]
  d\tilde{x} = \Delta\,dx,\qquad d\tilde{t}=dt,
\end{gather}
where all $A$'s are constants. The above groups are chosen as they leave the
Doyle--Pot\"emin canonical form~\eqref{eq:3} invariant, and there are
classifications of such Hamiltonian operators in low dimensions.
For various reasons, that we will explain in a forthcoming paper,
first-order operators of the type of $P$ preserve their form under the selected
transformations. So, the action of the above groups on bi-Hamiltonian
structures of KdV-type is well-defined.

\subsection{One dependent variable}

There is only one third-order homogeneous Hamiltonian operator (up to constant
multiples), namely $\mathrm D_x^3$. This form is stable under affine or
projective reciprocal transformations (see \cite{FPV14} and references
therein). The solutions of the system~\eqref{eq:9} are
\begin{equation}
  \label{eq:2}
  w^1 = c_1 u^1 + c_2,
\end{equation}
where $c$'s are constants. If $c_1\neq 0$ we obtain a linear PDE of no other
interest than the fact that it defines three first-order homogeneous
Hamiltonian operators, two of them are local and the third one is of Ferapontov
type (see \cite{scala26:_hamil}).

\subsection{Two dependent variables}
The affine classification of third-order operators, in Doyle--Pot\"emin
canonical form~\eqref{eq:3}, is
{\small
\begin{displaymath}
  f^{(1)}=\left(
    \begin{array}{cc}
      (u^{2})^{2}+1 &-u^{1}u^{2} \\-u^{1}u^{2} & (u^{1})^{2}
    \end{array}
  \right), ~~
  f^{(2)}=\left(
    \begin{array}{cc}
      -2u^{2} & u^{1} \\
      u^{1} & 0
    \end{array}
  \right), ~~
  f^{(3)}=\left(
    \begin{array}{cc}
      1 & 0 \\
      0 & 1
    \end{array}
  \right).
\end{displaymath}
}
The projective reciprocal classification reduces to the only case $f^{(3)}$.
From \eqref{eq:12},
\begin{displaymath}
  f_{ij} = \phi_{\alpha\beta}\psi^\alpha_i\psi^\beta_j,
\end{displaymath}
where $\alpha,\beta$ range from $1$ to $2$, $f_{ij}$ represents
the $i$-th row and $j$-th column of the $f$ matrix, $\phi_{\alpha\beta}$
represents the $\alpha$-th row and $\beta$-th column of the $\phi$ matrix,
$\psi^\alpha_i$ represents the $i$-th row and $\alpha$-th column of the $\psi$
matrix.  The decomposition in matrix language is written as
\begin{displaymath}
  f = \psi\phi\psi^{\mathsf T}.
\end{displaymath}
To distinguish matrix positions from tensor indices, denote a displayed
factor matrix by $\Psi=(\psi^\alpha_i)_{i,\alpha}$: its rows are indexed
by $i$ and its columns by $\alpha$. Thus the matrix
$\Pi=(\psi^\alpha_i)_{\alpha,i}$ in the inverse relation above is
$\Psi^{\mathsf T}$. In column-vector notation the Hamiltonian flux is
\[
 V=\Pi^{-1}(\eta u+\xi)
   =\Psi^{-\mathsf T}(\eta u+\xi),\qquad
 \Psi^{-\mathsf T}:=(\Psi^{\mathsf T})^{-1}.
\]
This convention also applies to the displayed three-dimensional factors.
The following are the corresponding $\psi^{(k)},\phi^{(k)}$ for each $f^{(k)}$:
\begin{gather}
  \label{eq:5}
 \phi^{(1)} = \begin{pmatrix}1&0\\
         0&1\\
         \end{pmatrix},\qquad
\psi^{(1)} = \begin{pmatrix}1&u^{2}\\
         0& -u^{1}
             \end{pmatrix},
             \\
       \phi^{(2)} = \begin{pmatrix}0&
         -1\\
         -1&0
                    \end{pmatrix}
                    ,\qquad
\psi^{(2)}=\begin{pmatrix}1&u^{2}\\
         0&
         -u^{1}
           \end{pmatrix},
           \\
       \phi^{(3)}=
\begin{pmatrix}1&0\\
         0&1
\end{pmatrix}
,\qquad
\psi^{(3)}=
\begin{pmatrix}1&0\\
         0&1
\end{pmatrix}.
\end{gather}
Then, we list the generic $\eta$'s and $\xi$'s for every metric in the above
classification:
  {\small
  \begin{gather*}
\eta^{(1)}=
\begin{pmatrix}c_1 &c_2\\ c_3&c_4\\
\end{pmatrix},
\quad
\xi^{(1)}=
\begin{pmatrix} c_5\\c_2
       \end{pmatrix},
       \\
       \eta^{(2)}=
\begin{pmatrix}c_1&c_2\\ c_3&c_4
\end{pmatrix},
\quad
\xi^{(2)}=
\begin{pmatrix} c_4\\c_5
       \end{pmatrix},
       \\
       \eta^{(3)}=
\begin{pmatrix}c_1&c_2\\ c_2&c_3
\end{pmatrix},
\quad
\xi^{(3)}=
\begin{pmatrix} c_4\\c_5
\end{pmatrix}.
\end{gather*}
}

\subsection{Three dependent variables} We have the following
classification~\cite{FPV14}:
{\footnotesize
\begin{gather*}
  f^{(1)}=\begin{pmatrix} (u^{2})^{2}+\mu & -u^{1}u^{2}-u^{3} & 2u^{2} \\
    -u^{1}u^{2}-u^{3} & (u^{1})^{2}+\mu(u^{3})^{2} & -\mu u^{2}u^{3}-u^{1} \\ 2u^{2}
    & -\mu u^{2}u^{3}-u^{1} & \mu(u^{2})^{2}+1
  \end{pmatrix}, \\ f^{(2)} = \begin{pmatrix}
    (u^{2})^{2}+1 & -u^{1}u^{2}-u^{3} & 2u^{2} \\
    -u^{1}u^{2}-u^{3} & (u^{1})^{2} & -u^{1} \\
    2u^{2} & -u^{1} & 1
  \end{pmatrix}, \quad f^{(3)} = \begin{pmatrix}
    (u^{2})^{2}+1 &  -u^{1}u^{2}&0 \\
    -u^1u^2 & (u^1)^2 & 0 \\
    0 & 0 & 1%
  \end{pmatrix}, \\ f^{(4)}= \begin{pmatrix} -2u^2 & u^1 & 0
    \\
    u^1 & 0 & 0
    \\
    0 & 0 & 1
  \end{pmatrix}, \quad f^{(5)}=\begin{pmatrix} -2u^2 & u^1 & 1
    \\
    u^1 & 1 &0
    \\
    1 & 0 & 0
  \end{pmatrix}, \quad f^{(6)} =
  \begin{pmatrix}
    1 & 0 & 0\\ 0 & 1 & 0\\ 0 & 0 & 1
  \end{pmatrix}.
\end{gather*}
}

The first family is considered with $\mu\ne\pm1$, as required by
nondegeneracy. All metrics and their inverse factors are used on open
sets where they are nonsingular.

We continue by showing the factorization of the above metrics, following what
we have done in the $2$-dimensional case. The notation is the same.
\begin{subequations}\label{eq:6}
\begin{gather}
  \phi^{(1)}=
\begin{pmatrix}1&0&0\\
         0&
         \frac{\mu
               -1}{
               2}&0\\
         0&0&
         \frac{\mu
               +1}{
               2}\\
     \end{pmatrix},
     \quad
\psi^{(1)}=
\begin{pmatrix}u^{2}&
         -1&
         -1\\
         -u^{1}&
         -u^{3}&u^{3}\\
         1&u^{2}&
         -u^{2}\\
       \end{pmatrix},
       \\
       \phi^{(2)}=
       \begin{pmatrix}1& -1&0\\ -1&0&0\\ 0&0&1
       \end{pmatrix},
       \quad
       \psi^{(2)}= \begin{pmatrix}
         1&0&u^{2}\\ 0&u^{3}& -u^{1}\\ 0& -u^{2}&1
       \end{pmatrix},
       \\
       \phi^{(3)} =
\begin{pmatrix}1&0&0\\ 0&1&0\\ 0&0&1
\end{pmatrix},
\quad
\psi^{(3)}=
\begin{pmatrix}1&0&u^{2}\\ 0&0& -u^{1}\\ 0&1&0
\end{pmatrix},
    \\
\phi^{(4)}=
\begin{pmatrix}0&0&1\\ 0&1&0\\ 1&0&0
\end{pmatrix},
\quad
\psi^{(4)}=
\begin{pmatrix}u^{2}&0& -1\\ -u^{1}&0&0\\ 0&1&0\\
\end{pmatrix},
    \\
\phi^{(5)}=
\begin{pmatrix}0&0&1\\ 0&1&0\\ 1&0&0
\end{pmatrix},
\quad
\psi^{(5)}=
\begin{pmatrix}u^{2}&0& -1\\ -u^{1}&1&0\\ -1&0&0
\end{pmatrix},
    \\
\phi^{(6)}=
\begin{pmatrix}1&0&0\\ 0&1&0\\ 0&0&1
\end{pmatrix},
\quad
\psi^{(6)}=
\begin{pmatrix} 1&0&0\\ 0&1&0\\ 0&0&1
\end{pmatrix}.
\end{gather}
\end{subequations}

For each canonical case $\nu$, write
\begin{equation}
  \label{eq:7}
  Z^{(\nu),\gamma}
    =\eta^{(\nu),\gamma}_{k}u^k+\xi^{(\nu),\gamma}.
\end{equation}
The corresponding Hamiltonian fluxes are
$V^{(\nu),i}=\psi^{(\nu),i}_\gamma Z^{(\nu),\gamma}$, with the inverse
convention just specified. The constants
$\eta^{(\nu),\gamma}_k$ and $\xi^{(\nu),\gamma}$ satisfy the linear
system~\eqref{eq:9}. Here $\nu$ labels the canonical case and $k$ is a
summation index. The resulting coefficient matrices are listed below.
  {\small
  \setlength{\arraycolsep}{4pt}
  \begin{gather*}
\eta^{(1)}=
\frac12\begin{pmatrix}
-(\mu+1)c_6-(\mu-1)c_3 &(\mu-1)c_7-(\mu+1)c_8 &(\mu-1)c_1-(\mu+1)c_4\\
2c_1&2c_2&2c_3\\2c_4&2c_5&2c_6
\end{pmatrix},
\\
\xi^{(1)}=
\begin{pmatrix} \frac{1}{2}(-c_5\mu-c_5-c_2\mu+c_2)\\c_7\\c_8
       \end{pmatrix}.
       \\
       \eta^{(2)}=
\begin{pmatrix}c_1&c_2&c_3\\ c_4&c_5&c_6\\ -c_6+c_3&c_7&c_1
\end{pmatrix},
\quad
\xi^{(2)}=
\begin{pmatrix} c_7\\c_8\\-c_5+c_2
       \end{pmatrix}.
       \\
       \eta^{(3)}=
\begin{pmatrix}c_1&c_2&c_3\\ c_3&0&c_4\\ c_5&c_6&0
\end{pmatrix},
\quad
\xi^{(3)}=
\begin{pmatrix} c_7\\c_8\\c_{2}
\end{pmatrix}.
\\
\eta^{(4)}=
\begin{pmatrix}c_1&c_2&c_3\\ -c_3&0&c_4\\ c_5&c_6&0
\end{pmatrix},
\quad
\xi^{(4)}=
\begin{pmatrix} c_7\\c_8\\-c_2
\end{pmatrix}.
\\
\eta^{(5)}=
\begin{pmatrix}c_1&c_2&c_3\\ c_4&c_5&c_6\\ c_3&-c_6&0
\end{pmatrix},
\quad
\xi^{(5)}=
\begin{pmatrix} c_7\\c_8\\-c_4-c_2
\end{pmatrix}.
\\
\eta^{(6)}=
\begin{pmatrix}c_1&c_2&c_3\\ c_2&c_4&c_5\\ c_3&c_5&c_6
\end{pmatrix},
\quad
\xi^{(6)}=
\begin{pmatrix} c_7\\c_8\\c_9
\end{pmatrix}.
\end{gather*}
}

\section{Commuting systems and their solution varieties}
\label{sec:bilinear-systems}

Throughout this section, $K$ is a field of characteristic zero.
For two flux vectors $w,z$, the pairwise commutation
condition is
\[
 w^i_{,p}z^p_{,j}=z^i_{,p}w^p_{,j},
\]
as in \eqref{eq:16}. We study this condition for the three explicit
families below. The labels $3,5,6$ distinguish the algebraic examples;
they are not identifications with the canonical metrics $f^{(\nu)}$.

In case $3$, with $u=(u^1,u^2)^{\mathsf T}$, put
\[
 w_c=\eta_c u+\xi_c,\qquad
 \eta_c=\begin{pmatrix}c_1&c_2\\c_3&c_4\end{pmatrix},\qquad
 \xi_c=\begin{pmatrix}c_5\\c_2\end{pmatrix}.
\]
The second flux $w_d$ is obtained by replacing every $c_i$ with $d_i$.
The constant matrix $\eta_c$ is not generally symmetric, so this
five-parameter affine family is not identified with the Hamiltonian
family for the constant two-dimensional metric.

For the two remaining examples let $u=(u^1,u^2,u^3)^{\mathsf T}$ and fix
\[
 B=\begin{pmatrix}u^2&0&-1\\-u^1&1&0\\-1&0&0\end{pmatrix}.
\]
This is the matrix displayed as $\Psi^{(5)}$ above, and $\det B=-1$.
In case $5$ define
\[
 w_c=B^{-1}(\eta_c u+\xi_c),\qquad
 \eta_c=\begin{pmatrix}c_1&c_2&c_3\\c_4&c_5&c_6\\c_3&-c_6&0\end{pmatrix},
 \quad \xi_c=\begin{pmatrix}c_7\\c_8\\-c_4-c_2\end{pmatrix}.
\]
In case $6$ use the same formula $w_c=B^{-1}(\eta_c u+\xi_c)$, now with
\[
 \eta_c=\begin{pmatrix}c_1&c_2&c_3\\c_2&c_5&c_6\\c_3&c_6&c_9\end{pmatrix},
 \qquad \xi_c=\begin{pmatrix}c_{10}\\c_{11}\\c_{12}\end{pmatrix}.
\]
Again, the second flux is defined by replacing $c$ with $d$.
These formulas use the ordinary inverse $B^{-1}$ and fix the ans\"atze
completely. They must be distinguished from the Hamiltonian
reconstruction $B^{-\mathsf T}(\eta u+\xi)$ of the preceding section;
we make no identification of the entire families with Hamiltonian
families for $f^{(5)}$ or $f^{(6)}$.

Expanding the commutation equations gives the three bilinear systems
analyzed below. In case $5$, the coordinates $c_7,c_8,d_7,d_8$ do not
occur; in case $6$, the absent coordinates are
$c_{10},c_{11},d_{10},d_{11}$. The full spaces of commuting parameter
pairs for these two ans\"atze are therefore respectively
$V(I_5)\times\mathbb A^4$ and $V(I_6)\times\mathbb A^4$.
In case $3$, the two absent coordinates $c_5,d_5$ are retained in $R_3$.
All these assertions concern parameter spaces for the stated fluxes.

The pairwise problem is distinct from the simultaneous construction of
a compatible first-order Hamiltonian operator: that construction uses
several fluxes, additional coefficients and further algebraic constraints.
Its parameter spaces must not be identified with the varieties defined
below. The present classification concerns precisely the three ideals
in the explicitly specified ambient rings.


For two columns $u,v\in K^2$ write $[u,v]=\det(u,v)$.
For $v_i=(c_i,d_i)^{\mathsf T}$ put $m_{ij}=[v_i,v_j]$, and let $D(W)$
denote the ideal of all $2\times2$ minors of a two-row matrix $W$.
For $\nu\in\{3,5,6\}$ let $T_\nu$ be the set of coordinate labels
and define
\[
 \begin{gathered}
 T_3=\{1,2,3,4,5\},\qquad T_5=\{1,2,3,4,5,6\},\\
 T_6=\{1,2,3,5,6,9,12\},\qquad
 R_\nu=K[c_i,d_i\mid i\in T_\nu].
 \end{gathered}
\]
We study the ideals $I_3\subset R_3$, $I_5\subset R_5$ and
$I_6\subset R_6$ generated by these three bilinear commutation systems.

To obtain economical presentations, expand the commutation equations
in $u$ and express their coefficient polynomials as rational linear
combinations of the minors $m_{ij}$. Collecting these coefficients in
rows, the presentations used here have matrix sizes
$4\times10$, $21\times15$ and $46\times21$, respectively, including
zero equations. Row reduction over $\mathbb Q$ gives ranks $3,9,15$.
Choosing convenient bases of their row spaces yields
\begin{align}
 I_3={}&(m_{23},\ m_{12}+m_{24},\ m_{13}+m_{34}),
 \label{eq:merge-I3}\\
 I_5={}&(m_{26},m_{36},m_{46},m_{56},m_{23},m_{24},m_{35},
 m_{16}+m_{25},m_{16}+m_{34}-m_{45}),\label{eq:merge-I5}\\
 I_6={}&(m_{19},m_{29},m_{39},m_{59},m_{69},m_{9,12},
 m_{26},m_{36},m_{56},m_{6,12},m_{2,12},m_{35},\notag\\*[-3pt]
 &\hspace{12mm}3m_{23}+m_{5,12},\ m_{3,12}+m_{5,12},\
 3m_{16}-3m_{25}+m_{5,12}).\label{eq:merge-I6}
\end{align}
In the first case, the four original polynomials are
$m_{23},m_{12}+m_{24},-m_{13}-m_{34},-m_{23}$, so the reduction
amounts simply to discarding a repetition and changing a sign.
In every case the original and displayed generators span the same
$\mathbb Q$-vector space: each is a constant linear combination of
the other. Both inclusions of generated ideals follow, and remain
valid over $K$ because $\mathbb Q\subset K$. Thus setting the displayed
generators equal to zero gives an equivalent polynomial system,
with the original ideal and its scheme structure preserved; no
polynomial in the unknowns has been inverted. We first study $I_3$
and then treat $I_5$ and $I_6$ together. All subsequent ideal identities
hold over $K$; geometric components and singular loci are understood
after extension to an algebraic closure, while the parametrizations
are valid on $K$-rational solutions.

\subsection{The ideal \texorpdfstring{$I_3$}{I3}}
\label{sec:merge-five-column}
We begin with the five-column system. Neither $c_5$ nor $d_5$ occurs
in its equations, so both are retained as free coordinates.

\begin{proposition}\label{prop:merge-three}
The ideal $I_3$ is geometrically prime, hence radical. Its solution
variety is geometrically irreducible of dimension $8$ and is isomorphic to
\[
 \{W\in\operatorname{Mat}_{2\times3}(K):\operatorname{rank}W\le1\}
 \times\mathbb A^4_K.
\]
All its solutions admit the polynomial parametrization
\begin{equation}\label{eq:merge-param3}
 v_1=w+t_1u,\qquad v_2=t_2u,\qquad v_3=t_3u,\qquad
 v_4=w,\qquad v_5=z,
\end{equation}
where $u,w,z\in K^2$ and $t_1,t_2,t_3\in K$ are arbitrary.
Its singular locus is
$\{v_1=v_4,\ v_2=v_3=0\}$, and is of dimension $4$.
\end{proposition}
\begin{proof}
Set $a=v_1-v_4$, an invertible linear change of coordinates leaving
$v_2,v_3,v_4,v_5$ unchanged. Then
\[
 m_{12}+m_{24}=[a,v_2],\qquad
 m_{13}+m_{34}=[a,v_3],\qquad m_{23}=[v_2,v_3].
\]
Consequently $I_3=D(a,v_2,v_3)$, extended by the four free coordinates
of $v_4,v_5$. The ideal of maximal minors of a generic $2\times3$
matrix is geometrically prime, and its rank-at-most-one variety has
dimension $2+3-1=4$. Polynomial extension therefore gives dimension
$4+4=8$ and preserves geometric primality. Every matrix of rank at most
one has columns $t_1u,t_2u,t_3u$, including the zero matrix;
this proves \eqref{eq:merge-param3} over every $K$.
The determinantal variety is smooth at rank-one matrices and singular
only at rank zero. Taking its product with $\mathbb A^4$ proves the
singular-locus assertion.
\end{proof}

\begin{corollary}\label{cor:merge-fibre3}
For fixed $c\in K^5$ put $\alpha=(c_1-c_4,c_2,c_3)$. The solution
fibre in $d$ has dimension $3$ when $\alpha\ne0$, with the unique
free-parameter description
\[
 d=(h+\lambda(c_1-c_4),\ \lambda c_2,\ \lambda c_3,\ h,\ k),
 \qquad \lambda,h,k\in K.
\]
When $\alpha=0$, every $d\in K^5$ is a solution, so the fibre has
dimension $5$. These are the only two fibre dimensions.
\end{corollary}
\begin{proof}
The first row of $(a,v_2,v_3)$ is $\alpha$ and the second is
$\beta=(d_1-d_4,d_2,d_3)$. If $\alpha\ne0$, vanishing of the three
minors is equivalent to $\beta=\lambda\alpha$ for a unique scalar
$\lambda$; $d_4=h$ and $d_5=k$ remain free. If $\alpha=0$, all
three minors vanish regardless of $\beta$. The exceptional parameter
locus $\{c_1=c_4,c_2=c_3=0\}$ has dimension $2$; its inverse image
has dimension $2+5=7$, and is not an additional irreducible component
of the eight-dimensional variety.
\end{proof}

\subsection{A common description for \texorpdfstring{$I_5$ and $I_6$}{I5 and I6}}
Consider independent two-component columns $a,x,y,p,q$ and
$b_1,\ldots,b_r$, where $r\in\{1,2\}$. Let $J_r$ be generated by
all brackets $[b_i,w]=\det(b_i,w)$, for $w$ any other column, together with
\begin{equation}\label{eq:merge-core}
 [x,p],\quad[x,q],\quad[y,p],\quad[y,q],\quad[p,q].
\end{equation}
Repeated brackets are counted only once. Thus each $b_i$ is joined
to every other vertex; among $x,y,p,q$ only the edge $\{x,y\}$ is
missing, and $a$ has no neighbours outside $\{b_1,\ldots,b_r\}$.
All ideals in the next proposition lie in the polynomial ring of these
$2(r+5)$ scalar coordinates. The notation $(b_1,\ldots,b_r)$ means the
ideal generated by both coordinates of every listed column.

\begin{proposition}\label{prop:merge-common}
The ideal $J_r$ is radical and has the irredundant prime decomposition
\begin{equation}\label{eq:merge-primes}
 J_r=P_1\cap P_2\cap P_3,\qquad
 \begin{cases}
 P_1=D(a,x,y,p,q,b_1,\ldots,b_r),\\
 P_2=(b_1,\ldots,b_r)+D(x,y,p,q),\\
 P_3=(b_1,\ldots,b_r,p,q).
 \end{cases}
\end{equation}
Writing $X_i=V(P_i)$, their dimensions are respectively $r+6$, $7$,
and $6$. Over every $K$, all solutions are given by the following
surjective polynomial parametrizations:
\begin{align*}
X_1:&\quad w=t_w u\quad\text{for every column }w;\\
X_2:&\quad a\text{ arbitrary},\quad
 (x,y,p,q)=(t_xu,t_yu,t_pu,t_qu),\quad b_i=0;\\
X_3:&\quad a,x,y\text{ arbitrary},\quad p=q=b_i=0.
\end{align*}
Here $u\in K^2$ and the displayed scalars are arbitrary, so zero and
degenerate configurations are included.
\end{proposition}
\begin{proof}
The ideal $J_r$ is a binomial edge ideal and hence is radical
by \cite[Corollary~2.2]{HHHKR}.
We determine its zero set over an algebraic closure. If the full matrix
has rank at most one, it lies in $X_1$. Otherwise every $b_i$ is zero:
a nonzero $b_i$, being dependent with every column, would force total
rank at most one. If $(x,y,p,q)$ has rank at most one, the point lies
in $X_2$. If it has rank two, then $p=q=0$, since either of these
columns, if nonzero, is dependent with each of the four core columns
by \eqref{eq:merge-core}. The point therefore lies in $X_3$.
The converse inclusions follow directly from the generators.

The displayed parametrizations prove geometric irreducibility.
The rank-at-most-one locus of a $2\times n$ matrix has dimension $n+1$;
thus $\dim X_1=r+6$ and $\dim X_2=2+5=7$, while
$X_3\simeq\mathbb A^6$. Their defining ideals are geometrically prime: $P_1$ is a generic
rank-at-most-one determinantal ideal, $P_2$ becomes such an ideal after
setting the $b_i$ equal to zero and adjoining the free coordinates of $a$,
and $P_3$ is generated by independent coordinates.
They are irredundant: $X_1$ contains points with $b_1\ne0$;
$X_2$ contains a rank-two point with $p\ne0$; and $X_3$ contains
points with $[x,y]\ne0$. These points belong to neither of the other
two components. Radicality and the Nullstellensatz now give
\eqref{eq:merge-primes} over the algebraic closure. Contracting to $K$
gives the same identity, since field extensions are faithfully flat.
The rank argument also proves the asserted parametrizations directly
on $K$-rational points.
\end{proof}

\begin{corollary}\label{cor:merge-geometry}
The pairwise intersections have dimensions $6,4,5$:
\begin{align*}
X_1\cap X_2&=\{b_i=0,\ \operatorname{rank}(a,x,y,p,q)\le1\},\\
X_1\cap X_3&=\{b_i=p=q=0,\ \operatorname{rank}(a,x,y)\le1\},\\
X_2\cap X_3&=\{b_i=p=q=0,\ [x,y]=0\}.
\end{align*}
The triple intersection equals $X_1\cap X_3$. The singular locus
of the reduced variety, over an algebraic closure, is
$(X_1\cap X_2)\cup(X_2\cap X_3)$.
\end{corollary}
\begin{proof}
Adding the defining conditions gives the stated intersections.
They are rank-one determinantal loci, with a free column $a$ in
the third case; the dimension formula gives $6$, $4$, and $2+3=5$.
The triple-intersection assertion follows from $X_1\cap X_3\subset X_2$.
A point on distinct components is singular, since its local ring is
not a domain. Away from these intersections, $X_3$ is smooth, $X_1$
is smooth except at the zero matrix, and $X_2$ is smooth except where
its four-column core vanishes. The exceptional points just listed
already lie in the pairwise intersections, proving the last assertion.
\end{proof}

\subsection{Radicals and solution varieties of \texorpdfstring{$I_5$ and $I_6$}{I5 and I6}}
The common description applies through the following invertible changes
of columns:
\begin{equation}\label{eq:merge-changes}
\begin{array}{c|ccccc|c}
 &a&x&y&p&q&(b_i)\\ \hline
 I_5&v_1&v_3&v_4&v_2&v_3+v_5&v_6\\
 I_6&v_1&v_2&v_5&v_3+v_5&v_{12}+3v_2&(v_6,v_9).
\end{array}
\end{equation}
These changes are invertible in the ambient rings $R_5$ and $R_6$
defined above; they discard none of their coordinates.

\begin{theorem}\label{thm:merge-main}
For $\nu=5,6$, put $s=m_{16}$ in $R_\nu$. Then
\[
 s\notin I_\nu,\qquad s^2\in I_\nu,\qquad
 \sqrt{I_5}=I_5+(s)=J_1,\qquad
 \sqrt{I_6}=I_6+(s)=J_2,
\]
where the last two equalities use \eqref{eq:merge-changes}.
Consequently each original ideal is nonradical. The nilradical of
$R_\nu/I_\nu$ is the nonzero principal ideal $(s+I_\nu)$, whose square
is zero. The solution sets have
exactly three geometrically irreducible components, as follows:
\begin{align*}
 V(I_5):\quad
 &\operatorname{rank}(v_1,v_2,v_3,v_4,v_5,v_6)\le1;\\
 &v_6=0,\quad\operatorname{rank}(v_2,v_3,v_4,v_5)\le1;\\
 &v_6=v_2=0,\quad v_5=-v_3;
 \qquad\text{dimensions }7,7,6.\\[2pt]
 V(I_6):\quad
 &\operatorname{rank}(v_1,v_2,v_3,v_5,v_6,v_9,v_{12})\le1;\\
 &v_6=v_9=0,\quad\operatorname{rank}(v_2,v_3,v_5,v_{12})\le1;\\
 &v_6=v_9=0,\quad v_3=-v_5,\quad v_{12}=-3v_2;
 \qquad\text{dimensions }8,7,6.
\end{align*}
Restoring the four free coordinates described at the beginning of the
section increases all component dimensions by four: they become $11,11,10$
for the full case-$5$ family and $12,11,10$ for the case-$6$ source ansatz.
The corresponding varieties and their singular loci are products with
$\mathbb A^4$.
Each line above specifies one component of the reduced-coordinate variety. Its defining prime ideal is obtained
by imposing the displayed linear equations and all minors in its rank
condition. In particular these are decompositions of the radicals,
not primary decompositions of the original ideals.
\end{theorem}
\begin{proof}
For $I_5$, adding $s$ to \eqref{eq:merge-I5} gives all brackets with
$v_6$ and, on the four core columns in \eqref{eq:merge-changes},
\[
 \begin{aligned}
 [x,p]&=-m_{23},& [x,q]&=m_{35},& [y,p]&=-m_{24},\\
 [y,q]&=-m_{34}+m_{45},& [p,q]&=m_{23}+m_{25}.
 \end{aligned}
\]
Their span is exactly the quadratic part of $I_5+(s)$, so this ideal
is $J_1$. For $I_6$, the last five generators in \eqref{eq:merge-I6}
transform to
\[
 [x,q],\quad-[y,p],\quad
 3[x,p]+[y,q],\quad[p,q]+3[x,p],\quad3[a,b_1]+[y,q].
\]
Here the last expression is the transform of the last generator in
\eqref{eq:merge-I6}. After adjoining $[a,b_1]=s$, these generate
precisely the five core brackets \eqref{eq:merge-core}; all other
generators give the brackets with $b_1,b_2$. Hence $I_6+(s)=J_2$.

The generators in \eqref{eq:merge-I5} and \eqref{eq:merge-I6} are
linearly independent in the vector space spanned by the distinct minors.
In either list, adjoining $s$ increases the dimension by one: in the
first list its coefficients are tied to $m_{25}$ and
$m_{34}-m_{45}$; in the second the last three generators have
independent nonzero coefficients in $m_{23},m_{3,12},m_{5,12}$.
Thus $s$ is not in their linear span and, since the ideals are
homogeneous and generated in degree two, $s\notin I_\nu$.

The Pl\"ucker identities give
\[
 s m_{25}=-m_{12}m_{56}+m_{15}m_{26}\in I_\nu,
 \qquad
 s m_{5,12}=m_{15}m_{6,12}+m_{1,12}m_{56}\in I_6.
\]
For $I_5$, multiplying $s+m_{25}\in I_5$ by $s$ proves
$s^2\in I_5$. For $I_6$, use
$h=s-m_{25}+\tfrac13m_{5,12}\in I_6$ to obtain
$s^2=sh+s m_{25}-\tfrac13s m_{5,12}\in I_6$.
Since $s^2\in I_\nu$, we have
$I_\nu\subseteq I_\nu+(s)\subseteq\sqrt{I_\nu}$.
Proposition~\ref{prop:merge-common} shows that $I_\nu+(s)$ is radical,
so the first inclusion also gives $\sqrt{I_\nu}\subseteq I_\nu+(s)$.
This proves the asserted equality of radicals. Passing to $R_\nu/I_\nu$
gives the nilradical $(s+I_\nu)$, and its square is zero because
$s^2\in I_\nu$. Substitution in
\eqref{eq:merge-primes} gives the listed components and dimensions.
\end{proof}

The parametrizations in Proposition~\ref{prop:merge-common} give all
solutions of both original systems without division by a parameter.
If a disjoint classification is required, take first the total-rank-at-most-one
locus, then total rank two with core rank one, and finally core rank two
(with $p=q=b_i=0$). These cases are disjoint and exhaustive.
For a nonzero rank-one core or full matrix, choosing its first nonzero
column as a pivot makes all scalar multiples unique; the zero matrix
is treated separately. The scaling redundancy of the global polynomial
parametrizations is thus harmless.

\subsection{Fibres of the six-column system}
For completeness, the dependence of the six-column system on a fixed row
$c=(c_1,\ldots,c_6)$ can also be recorded without additional elimination.

\begin{corollary}\label{cor:merge-fibres}
The fibre $\{d\in K^6:(c,d)\in V(I_5)\}$ is given by the following
five mutually exclusive cases; all displayed parameters are free:
\[
\setlength{\arraycolsep}{4pt}
\begin{array}{c|l|c}
\text{condition}&d&\text{dimension}\\ \hline
c_6\ne0&\lambda c&1\\
c_6=0,\ (c_2,c_3+c_5)\ne(0,0)
 &(u,tc_2,tc_3,tc_4,tc_5,0)&2\\
c_6=c_2=0,\ c_5=-c_3,\ (c_3,c_4)\ne(0,0)
 &(u,0,v,w,-v,0)&3\\
c_2=\cdots=c_6=0,\ c_1\ne0
 &(u_1,u_2,u_3,u_4,u_5,0)&5\\
c=0&(u_1,u_2,u_3,u_4,u_5,u_6)&6
\end{array}
\]
\end{corollary}
\begin{proof}
Use the three components in Theorem~\ref{thm:merge-main}.
If $c_6\ne0$, only the first component occurs and $d$ is proportional
to $c$. In the second case the third component is excluded, and the
nonzero first row of the four-column core forces its second row to
be proportional; the first component is already included in this family.
In the third case, the rank-one core condition forces
$v_2=0$ and $v_5=-v_3$ (use a nonzero first coordinate in $v_3$ or
$v_4$), so the second component is contained in the third on this fibre.
Its three free coordinates give the stated formula.
In the fourth case the second component permits arbitrary $d_1,\ldots,d_5$
and forces $d_6=0$; the other components add no points.
Finally every minor vanishes when $c=0$. The free parameters in each
row are uniquely recoverable from $d$, proving the dimensions.
\end{proof}

\section*{Acknowledgements}
RL is grateful to Raffaele Vitolo for his hospitality and support
during a research stay at the University of Salento.


\providecommand{\cprime}{\/{\mathsurround=0pt$'$}}
  \providecommand*{\SortNoop}[1]{}

\end{document}